\documentclass[aip,jcp,reprint,floatfix]{revtex4-2} 

\usepackage{amssymb}
\usepackage{amsmath}
\usepackage{amsfonts}
\usepackage{graphicx}

\usepackage{cancel}

\newcommand{\DFA}{\text{DFA}}

\newcommand{\xrm}{\text{x}}

\newcommand{\xc}{\text{xc}}

\newcommand{\Ts}{T_s}
\newcommand{\EH}{E_{\text{H}}}
\newcommand{\Ex}{E_{\text{x}}}
\newcommand{\Ec}{E_{\text{c}}}

\renewcommand{\vec}[1]{\mathbf{#1}} 
\renewcommand{\vr}{\vec{r}} 

\newcommand{\ibraketop}[3]{\langle#1|#2|#3\rangle}

\usepackage[normalem]{ulem}
\usepackage{color}
\usepackage{xcolor}

\definecolor{Mygrey}{gray}{0.80}
\definecolor{lteal}{rgb}{0.10,0.60,0.70}
\definecolor{dkred}{rgb}{0.80,0.10,0.00}

\newcommand{\comment}[1]{}

\newcommand*{\LightComments}{}%

\ifdefined\NoComments

 \newcommand\MT[2]{#2}

\else
 \ifdefined\LightComments

  \newcommand\MT[2]{\textcolor{green!70!black}{#2}}

 \else

  \newcommand\MT[2]{\textcolor{orange}{ \sout{#1}{#2}}}

\fi

\definecolor{mygreen}{RGB}{0,100,0}

\begin{document}

\title{Balancing density and energy errors in water-ion systems}


\author{Marzieh Talebi} \affiliation{School of Environment and Science, Griffith University, Nathan, Qld 4111, Australia} \affiliation{Quantum and Advanced Technology Research Institute, %
  Griffith University, Nathan, Qld 4111, Australia}
\author{Nathan Garland} \affiliation{Quantum and Advanced Technology Research Institute, %
  Griffith University, Nathan, Qld 4111, Australia}
\author{Timothy T. Duignan} \affiliation{School of Chemical Engineering, The University of Queensland, Brisbane, Australia}
\author{Tim Gould}\email{t.gould@griffith.edu.au}
\affiliation{Quantum and Advanced Technology Research Institute, %
  Griffith University, Nathan, Qld 4111, Australia}

\begin{abstract}
Density functional theory (DFT) generally offers a useful balance between accurate predictions and numerical efficiency.
The accuracy of electron densities predicted by DFT can also be important for describing intermolecular interactions, yet receives less attention than the accuracy of energies.
In this work, we tackle the problem of electron densities in water (two and three molecules) and water-ion (Na$^+$/Cl$^-$ plus one or two water molecules) systems.
We investigate how the fraction of Hartree-Fock (HF) exchange and PBE in a hybrid functional affects the accuracy of the molecular density.
For neutral water dimers and trimers, the mean absolute error in the mean-field interaction energy is smallest near 40–45\% Hartree–Fock exchange.
Across the six neutral and ionic cluster classes, both the mean-field and total interaction-energy errors average below 2 kcal/mol for a surprisingly high 80-90\% Hartree-Fock exchange.
\end{abstract}

\maketitle 

\section{Introduction}

Water is the most important (natural) solvent in chemistry.
However, we still struggle to describe even its basic behaviors by solving first principles density functional theory (DFT) calculations; leaving us unable to model key features for sufficiently accurate predictions.~\cite{villard2024structure}
Crucially, water has many unusual or unique features, including a polar molecular structure, strong intermolecular interactions, and self-ionization.~\cite{di_pino_water_2023}
Efficient and accurate modelling of water molecules -- and, in particular, their interactions with ions -- will allow us to predict and exploit these unusual features.~\cite{Duignan2020SolvationStructure,paesani2026potentials}

To understand why water is unusual, it helps to reflect on its basic chemistry and especially the role played by electron densities.
The oxygen in a water molecule attracts the shared electrons more strongly than hydrogen does.
Therefore, the electron density is not distributed uniformly across the molecule. There is partial negative charge around oxygen and partial positive charge around the hydrogens.
This leads to incomplete cancelation of electric fields due to the bent geometry.
Therefore, the water molecule always has a permanent electric dipole moment which interacts with those other molecules in water.
When we have two or more water molecules, the electron density of a molecule will be further distorted by its surrounding electric field and we will have polarization.
Charge transfer between molecules can also be an issue.~\cite{Torii2022SVDWater}
Crucially, these density-induced electric field effects influence hydrogen bonding and the total interaction energy.~\cite{duignan_liquid_2021}
The high polarity of water reflects an asymmetric electronic density distribution and leads to directional hydrogen bonding.~\cite{song_extending_2023} These polar interaction effects, particularly hydrogen bonding, contribute to the strong intermolecular cohesion of water. Moreover, these effects can be magnified and distorted by the presence of ions.~\cite{Duignan2020SolvationStructure}

It follows that obtaining accurate electronic densities for water is important, because the electron density plays a role in determining self-consistent properties such as the dipole moment.~\cite{Han2021WaterCharges} The directional nature of hydrogen bonding, the fluctuating electronic environment due to polarization, charge transfer, and many-body interactions require electronic structure methods that can describe both the local and non-local correlation effects.

DFT -- the workhorse of electronic structure prediction -- can struggle to accurately describe the particle density of water.~\cite{gould_step_2023,Sim2022DensityCorrectedDFT}
This matters because modeling water and water-ion systems (e.g. Na$^+$-water and Cl$^-$-water) helps us to understand how dissolved ions modify interactions in water and change its properties.~\cite{zhang2025electrolytes}
This work therefore proceeds to first discuss (theoretically) how densities affect the accuracy of density functional approximations (DFAs), before proceeding to demonstrate how tuning hybrid approximations can be used to minimize errors.
We then show the impact of the density-tuning strategy on predictions of water/water-ion clusters.
We then compare the exchange fractions favored by neutral water and by the water-ion clusters which minimize error in both density and total energies.
Finally, we conclude and discuss the impact of this work.

\section{Theory}
\label{sec:Theory}

\subsection{Introduction to density functional theory}

The core of DFT is based on the Hohenberg-Kohn (HK) theorem, which, in practical terms, dictates that the electron density of a many-body system in a ground state can explain all of the Hamiltonian features of the system.~\cite{HohenbergKohn1964}
More formally, the energy and other properties of the system can be defined as functionals of the density by exploiting a map between the external potential, $v_{\text{ext}}$, (e.g. the nuclear potential) and the electron density, $n$, associated with its ground state wave function.
Thus, given $n$ we can map $n\to v_{\text{ext}}$ and obtain all properties of the system.
Kohn-Sham (KS) density functional theory (DFT) transformed the HK theorem into a practical, yet formally exact approach, by writing the exact energy functional as~\cite{KohnSham1965},
\begin{align}
E_{\text{total}}[n] := T_s[n] + E_{\text{ext}}[n] + E_{\text{H}}[n] + E_{\text{xc}}[n]\;.
\end{align}
Here, $T_s$, $E_{\text{ext}}$, and $E_{\text{H}}$ are the KS kinetic energy, external energy, and Hartree energy functionals, respectively -- we will return to $E_{\text{xc}}$ shortly.
Importantly, by introducing the KS kinetic energy of \emph{non-interacting} particles with the same density as the \emph{interacting} systems, KS DFT greatly simplifies the many-electron problem by mapping it to many one-electron problems.
Specifically, KS DFT invokes solutions of the one-body orbital Hamiltonian,
\begin{align}
    \bigg( -\frac12\nabla^2 + v_{\text{ext}}
    + v_{\text{H}}[n] + v_{\text{xc}}[n] \bigg)\phi_k=&\epsilon_k \phi_k\;, 
    \label{eqn:KS}
\end{align}
where $\phi_k$ are the orbitals of an effective Hamiltonian.
Here $v_{\text{H}}=\tfrac{\delta E_{\text{H}}}{\delta n}$ and $v_{\text{xc}}=\tfrac{\delta E_{\text{xc}}}{\delta n}$ are functional derivatives of the energy functionals.
Once the one-electron problem is solved,
\begin{align}
    T_s[n]=& \sum_{i\in\text{occ}}\int\phi_i^*(\vr)[-\tfrac12\nabla^2\phi_i(\vr)] d\vr\;,
    \label{eqn:Ts}
    \\
    E_{\text{ext}}[n]=&\int v_{\text{ext}}(\vr)n(\vr) d\vr
    \label{eqn:EExt}
    \\
    E_{\text{H}}[n]=&\int n(\vr)n(\vr')\frac{d\vr d\vr'}{2|\vr-\vr'|}
    \label{eqn:EH}
\end{align}

can readily be calculated from the orbitals and density $n=\sum_{i\in \text{occ}}|\phi_i|^2$.

The remaining part of the energy, $E_{\text{xc}}$, is the exchange-correlation energy which includes non-classical electron-electron interactions and is defined as,
\begin{align}
E_{\text{xc}}[n]=&\{ \ibraketop{\Psi_n}{\hat{T}}{\Psi_n}-\ibraketop{\Phi_n}{\hat{T}}{\Phi_n} \}
\nonumber\\&
+ \{ \ibraketop{\Psi_n}{\hat{V_\text{ee}}}{\Psi_n}
- E_H[n] \} \;.
\end{align}
Here, $\Psi_{n}$ is the many-electron ground state wavefunction of the interacting system, and $\Phi_{n}$ is the (Slater Determinant constructed from the occupied KS orbitals) ground state wavefunction of the non-interacting system.
The subscripts indicate that both have the same density, $n$.
Density functional theory (DFT) principles are exact;
however, the exchange-correlation energy functional is unknown in general.

An important technical point to mention here is the relationship between exact density functionals, and self-consistent functionals.
A self-consistent functional is one in which the density, $n$ (strictly $n[v_{\text{ext}}]$), is from the ground state of $v_{\text{ext}}$.
However, Eqs~\eqref{eqn:Ts}--\eqref{eqn:EH} are defined for arbitrary input densities.
This distinction becomes important in the next section where we consider DFAs.

\subsection{Density functional approximations}

Modern Kohn-Sham DFT is able to draw from a plethora of density functional approximation (DFA), in which the energy is approximated by
\begin{align}
    E_{\text{total}}[n^{\DFA}] :=& T_s[n^{\DFA}] + E_{\text{ext}}[n^{\DFA}] + E_{\text{H}}[n^{\DFA}] 
    \nonumber\\&
    + E_{\text{xc}}^{\DFA}[n^{\DFA}]\;.
    \label{eqn:EDFA}
\end{align}
The ground state solution of Eq.~\eqref{eqn:EDFA} yields similar effective one-body Hamiltonians to the exact case.
We obtain
\begin{align}
    \bigg( -\frac{1}{2} \nabla^2 + v_{\text{ext}} + v_H[n^{\text{DFA}}] + v_{\text{xc}}^{\text{DFA}}[n^{\text{DFA}}] \bigg) \phi^{\text{DFA}}_k
    =& \epsilon_k^{\text{DFA}} \phi_k^{\text{DFA}}
    \label{eqn:KS_DFA}
\end{align}
where $n^{\text{DFA}}(\vr)=\sum_{i\in\text{occ}}|\phi_i^{\text{DFA}}|^2$ and $v_{\text{xc}}^{\text{DFA}} = \tfrac{\delta E_{\text{xc}}^{\text{DFA}}}{\delta n}$ is an approximation to the exact (yet unknown) $v_{\text{xc}}[n]$.
Importantly, although Eq.~\eqref{eqn:KS_DFA} is virtually identical to Eq.~\eqref{eqn:KS}, the use of a DFA for $v_{\text{xc}}^{\text{DFA}}$ changes the orbital solutions, $\{\phi^{\DFA}_i\}$, and thus
solving Eq.~\eqref{eqn:KS_DFA} self-consistently gives the approximate density $n^{\DFA}$ for the same external potential $v_{\rm ext}$~\cite{Kanungo2019}. The superscript labels the approximation used to obtain that density.


\subsubsection{Hybrid approximations and GKS theory}
\label{sec:GKS}

Many modern DFAs are of ``hybrid functional'' form,  which exploit cancellation of errors between Hartree-Fock (HF) theory and standard DFAs.~\cite{Seidl1996GKS}
For the purpose of this work we will consider hybrids based on generalized gradient approximations (GGAs); but note that similar issues can surface in meta-GGAs as well~\cite{Mardirossian2017MGCDB84}.
This method helps us to find mechanisms of error as well, and not simply determine an accurate result, which can be hard to isolate with machine learning in the workflow. Therefore, despite the progress of machine learning assistance in the modern era, it is important to work on traditional DFT to understand the physical mechanisms, in order to generate more accurate results in efficient workflows.\cite{Bremond2026ContemporaryDFT}
The HF energy functional is non-local, as it depends on the properties of occupied orbitals and their pairwise exchange interactions, so is able to capture some long-range quantum effects.
GGAs are semi-local, as they depend only on the density at a given point and their local variation around that point (density gradient). Therefore, they can only indirectly address long-range effects.\MT{}{\cite{Perdew2010}}

By interpolating between these two approaches to reduce errors, a hybrid functional can make a balance between efficiency and accuracy.
This designing of functionals is done through physical principles.
The exact constraints are mathematical conditions that the exact exchange-correlation (xc) functional must satisfy.
We can use exact constraints and physically meaningful reference systems (“norms”) to guide the construction.~\cite{kaplan_predictive_2023}
These hybrid functionals are successful, not simply because they “add a bit of Hartree–Fock exchange” but, because they create a balance between the non-local Fock exchange operator and the local, approximate remainder potential.

Specifically, the total energy of a hybrid functional may be written as
\begin{align} 
    E_{\text{total}} := \Ts + E_{\text{ext}} + \EH + \alpha \Ex^{\text{HF}} + (1-\alpha) \Ex^{\DFA} + \Ec^{\DFA},
    \label{eq:hybrid_energy}
\end{align}
where T$_{\text{s}}$ is the kinetic energy of electrons, E$_{\text{ext}}$ term accounts for the interaction between the electrons and the external potential, and E$_{\text{H}}$ term is classical Coulomb interaction between the electron density distributions. 
$E_{xc}$ is the exchange-correlation energy, which is separated into:
the Hartree-Fock exchange energy, $\Ex^{\text{HF}}$, which accounts for antisymmetry of the electronic wave function and the exchange interaction between electrons with the same spin; the exchange DFA, $\Ex^{\DFA}$, which is a density functional approximation for $\Ex^{\text{HF}}$; and the correlation DFA, $\Ec^{\DFA}$, which approximates all the unknown correlation contributions.
The interpolation constant, $\alpha$, is a parameter for tuning the hybrid functional.

Finally, we note that practical implementation of hybrids is almost always done through the use of generalized Kohn-Sham (GKS) theory.~\cite{Seidl1996GKS,GorlingLevy1997Hybrid}
GKS theory yields slightly different formal definitions of $T_s$ and $E_{\text{x}}$ compared to standard KS theory, but in practice the difference is minimal.~\cite{garrick_exact_2020}

\subsection{Improving DFAs through benchmarking}

For many small systems, it is possible to compute highly accurate energy results, which can be used to `benchmark' the accuracy of DFAs.
These benchmark calculations let us identify where DFAs work well, and also how they can be improved.
Typically, such benchmarking involves comparing energy \emph{differences} in DFAs and reference calculations.
By considering differences, systematic errors in DFAs (e.g. errors caused by treatment of core electrons) can be eliminated from the comparison.
Benchmarking has yielded DFAs that can achieve remarkably high accuracy, on many systems, at moderate computational cost.
These highly accurate DFAs may then be applied to large systems, for which higher accuracy approaches are computationally infeasible.
Furthermore, benchmarking can be used to optimize DFAs -- a strategy that we will refer to as data-driven design of DFAs.
Typically this involves optimizing free parameters, e.g. $\alpha$ in Eq.~\eqref{eq:hybrid_energy}, so that overall errors in a chosen benchmark set are minimized.
The earliest data-driven DFAs fit one or two parameters to small benchmark data sets.
Modern data-driven DFAs typically contain up to a few tens of parameters \cite{mardirossian_b97x-v_2014}, although machine-learning approaches can substantially increase the number of trainable parameters.\cite{palos_density_2022,luise_accurate_2025}

\subsubsection{Benchmarking on energies}

Historically, DFA development focused on embedding more physics to improve the quality of energies, with at most a few empirical parameters used to fill in gaps.
Improvements in the approximate energy functional were often accompanied by improvements in its self-consistent density.
In more recent years, this trend of improving densities and energies together has broken down, with modern data-driven DFAs prioritizing energy accuracy and inadvertantly sacrificing density accuracy via unconstrained functional design.

Fitting a DFA to short-range interaction energies can reward error cancellation that fails when long-range electrostatics and polarization become important.~\cite{zhuang_machine_2025} For water and simple ions, short-range interactions can already be sampled extensively in small clusters at coupled-cluster accuracy and learned by a machine-learning interatomic potential (MLIP)~\cite{paesani2026potentials}. The harder problem is the collective response of a much larger environment, where generating comparable high-level training data is often prohibitively expensive. A DFA that gets this response right would be valuable both for direct simulation and as a source of reference data for MLIPs.

\subsubsection{Understanding (and benchmarking on) density errors}
\label{delocalization-error}

To improve DFAs and create more accurate simulations, we need to understand and mitigate errors in both the energy and density.\cite{Sim2022DCDT}
The energy problem has been discussed at length elsewhere~\cite{Goerigk2017GMTKN55, Mardirossian2017MGCDB84, Liang2025GSCDB137, paesani_potentials_2026} and key elements are summarized in the previous section.
A recent study showed that both functional-driven and density-driven error has a significant impact in DFT,\cite{Aouina2026} and although functional-driven errors have a big impact, density-driven errors also have a significant impact for certain functionals and materials. \cite{Aouina2026}
Here, we shall focus on errors in the density.
The most widely explored problem with densities from existing DFAs are fluctuations in the density due to delocalization errors, which can make predictions inaccurate.~\cite{Bryenton2022} 
Despite decades of research, no single functional eliminates delocalization errors.

Delocalization errors remain one of the biggest challenges in DFT today, and ongoing research is focused on overcoming any resulting inaccuracies.\cite{dawson_density_2022}
Delocalization errors have three major origins:
i) self-interaction, i.e. that an electron should not `feel' any effect from itself and $E_{\mathrm{H}}[n_i] + E_{\mathrm{xc}}^{\mathrm{approx}}[n_i]$ should be zero; 
ii) fractional charge, i.e. when part of a molecule effectively has a non-integer number of electrons but the DFA does not exhibit the correct piecewise linear behaviour of energy versus the number of electrons;
and iii) incorrect treatment of the exchange(-correlation) (xc) hole (detailed shortly), i.e. the reduction in probability of finding a second electron near an existing electron. 

In understanding delocalisation errors, it is helpful to rewrite the xc energy,
\begin{align}
E_{\mathrm{xc}} = \frac{1}{2}\int d\mathbf r\,n(\mathbf r)\int d\mathbf r'\,\frac{n_{\mathrm{xc}}(\mathbf r,\mathbf r')}
{|\mathbf r-\mathbf r'|}
\end{align}
in terms of the xc hole, $n_{\xc}(\vr,\vr')$.
This can be further split into the exchange hole (from the Pauli exclusion principle and the antisymmetry of the electronic wavefunction) and the correlation hole (from Coulomb repulsion\cite{perdew_self-interaction_1981}).
It follows from Fermionic statistics that there is a complete shortage of one electron (i.e. the hole is normalized to one).
Therefore, the xc density should be true in this condition:
\begin{align}
\int n_{\mathrm{xc}}(\mathbf r,\mathbf r')\,d\mathbf r'=-1\;.
\label{eqn:xc_hole}
\end{align}
Whilst most DFAs do satisfy Eq.~\eqref{eqn:xc_hole} in their construction, model holes can exhibit errors that lead to (de)localization errros.

Hartree-Fock solves the self-interaction problem by including the exact exchange-energy term, but this comes at the expense of a delocalized (i.e. spread out) hole, unlike the true xc hole.~\cite{janesko_reducing_2017}
By contrast, DFAs are usually not free of self-interaction, but do offer a localized treatment of the xc hole.
These contrasting models lead to differences in the fractional charge behaviour.
In exact theory, the energy is linear in charge, whereas HF yields concave energy behaviour and standard DFAs (i.e. non-hybrids) yields convex energy behavior.\cite{Schmidt2016SelfInteraction}
Crucially, these contrasting behaviours have led to a useful strategy for fixing delocalization errors: mixing a fraction, $\alpha$, of HF exchange with a fraction of DFA exchange to cancel errors to form a hybrid-DFA.

Tuning $\alpha$ in hybrid-DFAs can be exploited to optimize performance, by balancing delocalization and localization errors in the exchange-correlation functionals.
For most systems, there is an optimal $\alpha$ that balances localized and delocalized behaviours and thus seriously reduces or entirely eliminates delocalization errors in resulting calculation.
However, the optimal parameter, $\alpha_o$, depends on both the system and DFA (e.g. PBE or LYP).
However, even this popular strategy does not guarantee that the resulting density is optimal -- in the sense of being `as close as possible' to the true density of the system.

To understand this point, let us first recognise that we can write the energy of a self-consistent calculation using a DFA in the following form,
\begin{align}
E^{\text{DFA}}_{\text{total}}[n^{\text{DFA}}] := F_{\text{MF}}[n^{\text{DFA}}] + E^{\text{DFA}}_{\text{xc}}[n^{\text{DFA}}]\;.
\label{eqn:Etotal}
\end{align}
The errors in Eq.~\eqref{eqn:Etotal} appear from two sources - the DFA itself, $E_{\text{xc}}^{\text{DFA}}$ and the use of an incorrect self-consistent density, $n^{\text{DFA}}$.
The crucial point to recognise at this stage is that the only approximation in $F_{\text{MF}}$ is the use of $n^{\text{DFA}}$ but the other term, $E^{\text{DFA}}_{\text{xc}}[n^{\text{DFA}}]$, involves an approximate energy functional of an approximate density.
It follows that errors in $F_{\text{MF}}[n^{\DFA}]$ and $E_{\xc}^{\DFA}[n^{\DFA}]$ can potentially cancel out.

We are now ready to consider $F_{\text{MF}}$ in more detail.
For the exact functional we may write,
\begin{align}
E_{\text{total}}[n] := F_{\text{MF}}[n] + E_{\text{xc}}[n]\;.
\label{eq:hybrid_energy_MF}
\end{align}
Here,
\begin{align}
    F_{\text{MF}}[n]=T_s[n] + E_{\text{ext}}[n] + E_{\text{H}}[n]
\end{align}
is the mean-field part, including the noninteracting kinetic, external-potential and Hartree energies. The following equations separate this contribution from exchange and correlation,

\begin{align}
E_{\text{SCF}} := F_{\text{MF}}[n_{\text{sys}}] + E_{\text{xc}}[n_{\text{sys}}]
\end{align}
for the exact (yet unknown) case, and
\begin{align}
E^{\text{DFA}}_{\text{SCF}} := F_{\text{MF}}[n^{\text{DFA}}_{\text{sys}}] + E^{\text{DFA}}_{\text{xc}}[n^{\text{DFA}}_{\text{sys}}]
\end{align}
for an approximation. This separation is useful for interaction energies because a change in the density changes the external potential and Hartree energies directly and the kinetic energy through the orbitals. Comparing their sum on the approximate and reference densities puts the discrepancy on the same energy scale as binding, without choosing another approximate exchange--correlation functional to score the densities.~\cite{gould_step_2023} We therefore use the mean-field error,
\begin{align} 
    \text{MFErr}^{\text{DFA}}_{\text{sys}} = F_{\text{MF}}[n^{\text{DFA}}] - F_\text{MF} [n_{\text{sys}}]\;.
    \label{eq:Err}
\end{align} 
Here both evaluations refer to the same nuclear geometry. In an interaction energy, we subtract the corresponding fragment contributions. A small residual can arise when component or fragment errors cancel, so agreement in this quantity establishes agreement in one energy-sensitive measure of the density.

\section{Improving the quality of water simulations}
\label{sec:3}

 Water molecules with their polar structure are still one of the most mysterious substances in the world.
Many studies have been conducted on different phases of water. Many different crystalline forms of ice have been found, and we suspect more exist~\cite{monserrat_liquid_2020}.
Accurate modeling of water and understanding behavior of ions in water have variety of benefits from leading to innovations in battery chemistry~\cite{duignan_born_2020} to biology, physiology, climate change, and environmental chemistry.~\cite{paesani_potentials_2026}
Water is often used as a solvent for chemical reactions.~\cite{lu_development_2024}
In solvent environments, electron density fluctuations play a critical role in hydrogen bonding, solvation energies, and dielectric~\cite{villard2024structure}.
It is therefore important that we can capture the electron density of water molecules accurately, in order to avoid introducing additional errors.

In Section~\ref{sec:Theory} (and especially {\ref{sec:GKS}}) introduce a convenient tool for this purpose -- tuning of $\alpha$ in hybrid approximations to cancel errors.
By tuning $\alpha$ in hybrid functionals, we can optimize the performance of DFT for different molecular environments.
Specifically, in this work we vary $\alpha$ in a range of zero to one, switching from a pure PBE functional at $\alpha=0$ through to HF + PBE correlation and HF at $\alpha=1$.
Traditionally, tuning of DFAs is carried out to improve energies.
But one point is missing in typical analyses of errors --  not only are energies approximated, but electron densities are also approximated.
This reflects Hohenberg-Kohn~\cite{HohenbergKohn1964} and Kohn-Sham's~\cite{KohnSham1965} theories showing that the ground state energy is related to the ground state density.
Therefore, energy errors are also related to density errors.
Many properties (e.g. dipole moments and long-range interactions) in chemistry and physics depend explicitly on electron densities, not just energies.
By understanding and improving densities, we can potentially improve the use of DFAs, by offering insights into how molecular arrangements influence electronic properties, aiding in the understanding of solvation effects, molecular clusters, and material properties.

The rest of this paper will first introduce strategies for this purpose, before testing them and concluding.
We start working on dimers because dimer is the simplest system in which the interaction between two water molecules can be studied directly.
In dimers we can clearly see if the electronic structure method can describe the interaction between them correctly. 
With adding another water molecule and having water trimer we can study how the presence of the third molecule changes the interactions between the other two.
As hydrogen bonding is not completely pairwise, the electronic structure of a water molecule depends on its surronding molecules. 
Working on dimers and trimers is good because we have a clean benchmark system, with low cooperativity, and we don't look at the impacts that molecules can have on each other (many body effects).
When the number of water molecules is large enough, they behave like a bulk.
The hydrogen bonding network continues, we will have many-body interaction, density fluctuations, and changing Molecular orientation constantly.
For working on the bulk of water, we need to consider periodic boundary conditions and don't have surface impact too.\cite{cukrowski_allbody_2024}.

\subsection{Eliminating systematic errors in water}

Let us first recognise that good energy performance doesn't mean good density performance.
For modeling systems where electron density matters, such as in solvents, focusing only on energy will miss key parts of the picture, especially for long-range interactions which depend sensitively on the electron density~\cite{zhuang_machine_2025}
Most hybrid DFAs have been optimized for accurate energies, but not densities.
Those functionals may give reliable energy predictions, but their electron density can be inaccurate due to delocalization errors.
A series of recent works by Sim and co-workers~\cite{kim_analyzing_2026} has touched on this problem, via the concepts of functional-driven errors and density-driven errors.
These two measures separate systematics/non-systematic errors in energies from their counterparts in densities.
In the case of water, deficiencies in the density-driven error can be cancelled by the functional-driven error\cite{kaplan_how_2024}.
However, the functional-driven/density-driven decomposition depends on the specific approximation chosen.
For the present work we employ the mean field error [Eq.\ref{eq:Err}] as a means to test density errors as it does not depend on any DFA so can be evaluated for any `exact' density (e.g. the density from a CCSD or FCI calculation).
The mean field energy of any DFA is obtained automatically within any existing DFT code, as the Kohn-Sham orbitals (required to calculate $T_s[n_{\text{(H$_2$O)$_n$}}^{\DFA}]$) are solved self-consistently and used to produce the density.
We may therefore obtain,
\begin{align}
    \text{MFErr}_{\text{(H$_2$O)$_n$}}^{\alpha}
    :=F_{\text{MF}}[n_{\text{(H$_2$O)$_n$}}^{\alpha}]
    - F_{\text{MF}}[n_{\text{(H$_2$O)$_n$}}]
    \label{eqn:FMFalpha}
\end{align}
as a function of the hybrid tuning parameter $\alpha$.
The optimal value of $\alpha$ is therefore the one that makes the error zero, or very small.

\newcommand{\DensErr}{\text{DensErr}}
At this point, it is important to note that systematic density errors can take two forms: i) those that cancel out systematically in density differences (e.g. near nuclei); and ii) those that cancel only with energy terms (e.g. from polarization).
To this end, the present work addresses errors of form,
\begin{align}
    \DensErr[\text{$($H$_2$O$)_n$}]
    :=&
    \text{MFErr}_{\text{(H$_2$O)$_n$}}^{\alpha}
    - \sum_{k=1}^n\text{MFErr}_{\text{[H$_2$O$]_k$}}^{\alpha}
    \label{eqn:DensErr}
\end{align}
where the first term is Eq.~\eqref{eqn:FMFalpha} for the (H$_2$O)$_n$ cluster, and the sum involves its counterparts for the constituent water molecules.
By taking the difference between the cluster and its constituents, we reduce the contribution of errors that systematically cancel.

\subsection{Optimizing density errors through KS inversion}

While the mean field energy of any DFA is easy to obtain -- as it comes directly out of the SCF calculations -- the mean field energy of an exact reference density is more challenging as we must first compute the orbitals, $\phi_i[n]$, for use in $T_s[n]$ and $E_{\xrm}[n]$.
Kohn-Sham inversion\cite{nam_measuring_2020} algorithms must be employed for this purpose.
Conveniently, CCSD densities of water clusters are straightforward to invert via simple iterative algorithms.
This allows us to easily generate $F_{\text{MF}}[n]$ for water clusters, (H$_2$O)$_n$, with $n=1\ldots 3$.
The resulting $T_s$ and derived quantities will be nearly exact.
We provide the code as part of the Supplementary Material.
We do introduce an approximation for hybrids, where we need to employ a GKS inversion~\cite{garrick_exact_2020} which is numerically more costly than the conventional KS inversion due to the inclusion of a non-local Fock operator $\hat{V}_{\xrm}[n]$.
We therefore instead make an approximation that $\hat{V}_{\xrm}[n]\approx \hat{V}_{\xrm}[n^{\DFA}]$ can be approximated by its DFA counterpart.

To understand the challenge, we recognize that
\begin{align}
    \hat{V}_{\xrm}^{\alpha}[n]
    =&-\int |\rho_s^{\alpha}[n](\vr,\vr')|^2
    \frac{d\vr'}{|\vr-\vr'|}
\end{align}
invokes the KS one-body reduced density matrix $\rho_s^{\alpha}[n]=\sum_{i\in\text{occ}}\phi_i^{\alpha}[n]^*(\vr)\phi_i^{\alpha}[n](\vr')$ so is an explicit orbital functional.
Note that these quantities are functionals of $n$ and functions of $\alpha$.
We would thus need to update $\hat{V}_{\xrm}^{\alpha}[n]$ at each step of the iterative cycle and this is more costly than any of the operations in regular KS inversion.
To understand the solution, we make use of the result~\cite{garrick_exact_2020} that errors in T$_\text{s}$[n] are quadratic in $\alpha$, with a very small pre-factor in practice.
Thus, setting $\hat{V}_{\xrm}^{\alpha}\approx \hat{V}_{\xrm}^0$ introduce minimal additional errors.
Moreover, the purpose of tuning $\alpha$ is to find an optimal hybrid for which $n^{\DFA,\alpha}\approx n$.
We may thus set $\hat{V}_{\xrm}^{\alpha}\approx \hat{V}_{\xrm}^{\DFA,\alpha}$ with minimal error at the crucial optimal $\alpha$.
Our final step is to find the optimal $\alpha$.
To this end we compare the difference between hybrid DFA calculations with their reference counterparts.
Then, by minimizing the value of,
\begin{align}
    \Delta\DensErr^{\alpha}:=|\DensErr^{\alpha} - \DensErr^{\DFA,\alpha}|
    \label{eqn:DensErr_alpha}
\end{align}
[by using exact and DFA densities in Eq.~\eqref{eqn:FMFalpha}] as a function of $\alpha$, we are able to systematically eliminate density errors in water by seeking an optimal $\alpha$ that minimizes Eq.~\eqref{eqn:DensErr_alpha}.
Note, that this strategy completely ignores the quality of overall energies, as $F_{\text{MF}}$ excludes the xc part of the energy.
The following sections detail the precise calculations we carried out using this strategy and the results therefrom.

\begin{figure}[ht]
    \centering
    \includegraphics[width=\linewidth]{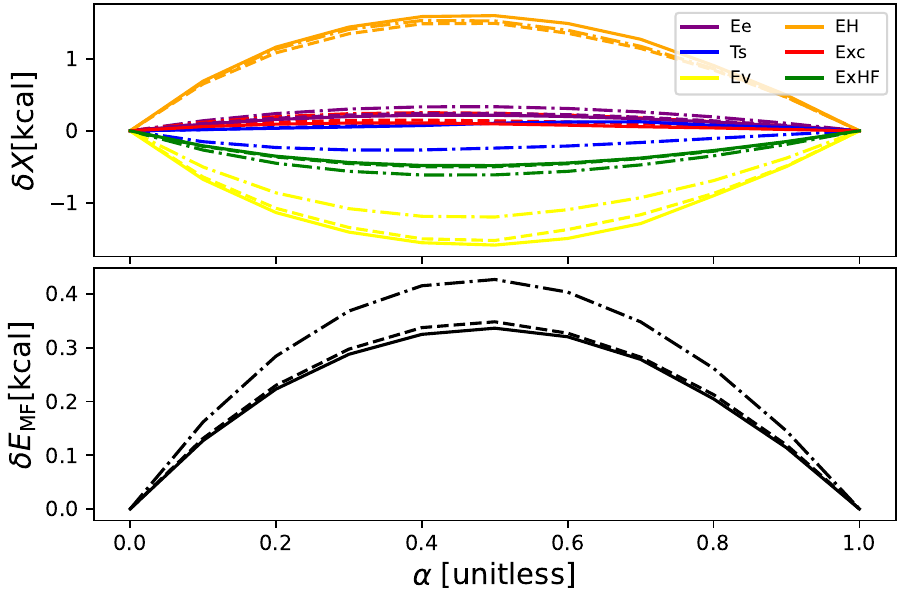}
    \caption {Departure of water-dimer interaction-energy components from linear interpolation between the $\alpha=0$ and $\alpha=1$ endpoints [Eq.~\eqref{eq:deviation_energy}]. In the top panel, colours identify the electronic energy ($E_e$, purple), kinetic energy ($T_s$, blue), external-potential energy ($E_v$, yellow), Hartree energy ($E_{\rm H}$, orange), exchange--correlation energy ($E_{\rm xc}$, red) and Fock exchange energy ($E_{\rm x}^{\rm HF}$, green). In the bottom panel, MF denotes mean field, $F_{\rm MF}=T_s+E_v+E_{\rm H}$. The dash-dotted, dashed and solid curves correspond to cc-pVDZ, cc-pVTZ and cc-pVQZ, respectively.}
    \label{deviationdimerplot2.png}
\end{figure}

\begin{figure*}[t!]
    \centering
    \includegraphics[width=0.49\linewidth]{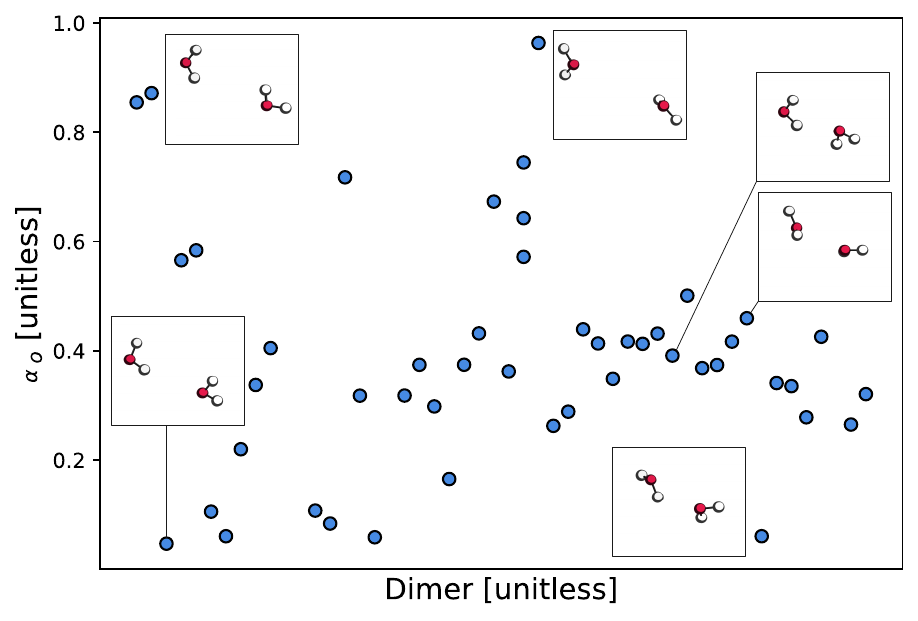}
    \includegraphics[width=0.49\linewidth]{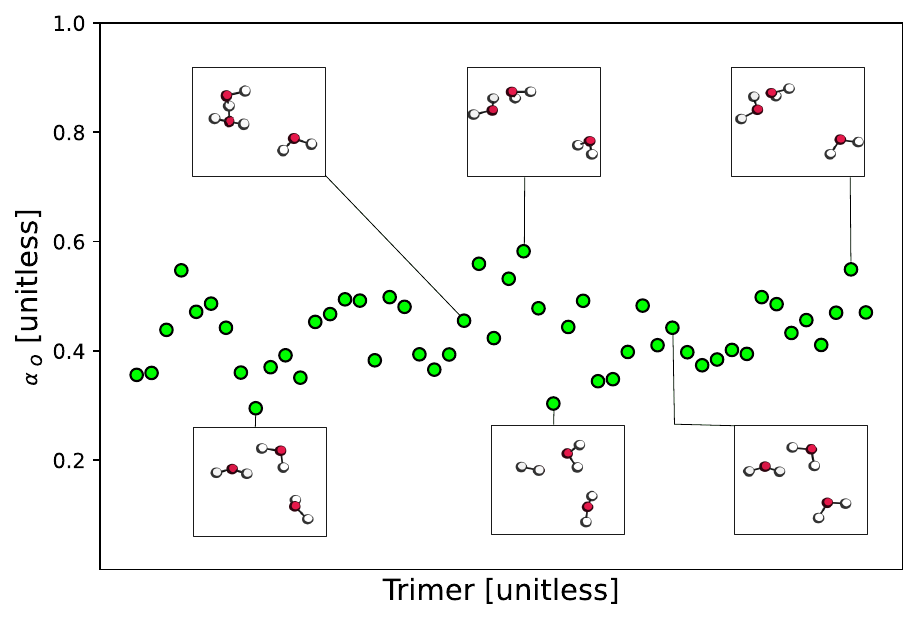}

    \caption{Optimal HF exchange fraction, $\alpha_o$, as a scatter plot versus water dimers (left, presented in arbitrary order) and trimers (right, also arbitrary) determined where the density error [Eq.~\eqref{eqn:DensErr_alpha}] vanishes.
    The insets show the molecular geometries of six selected molecules: four outliers and two randomly selected examples.
    }
    \label{alphadimer}
\end{figure*}

\section{Results}

We start by investigating a two-body system (dimer) of water.
Water dimers probe a single intermolecular interaction -- capturing some hydrogen bonding and other interactions.
Adding a third molecule allows us to examine how a neighbouring water modifies the interactions.
Both clusters are small enough for coupled-cluster reference calculations, so they provide a first test of approximations intended for larger water networks.
We report interaction energies, $E_{\text{int}}=E_{(\text{H$_2$O})_n}-\sum_{k=1}^{n} E_{\text{[H$_2$O]}_k}$, throughout, taking the energy of each cluster relative to the sum of its constituent fragment energies.
Eq.~\eqref{eqn:DensErr} applies the same subtraction to the density (mean field) error.

Crucially, both the energy and electron density in a molecule are affected by collective electrostatic and exchange–correlation environment created by surrounding molecules.
Thus, studying many-body systems is important when seeking to understand bulks like liquid water, as trends observed in dimers and trimers can often extend to larger systems.

\subsection{Understanding and minimizing basis set errors}

Figure~\ref{deviationdimerplot2.png} examines how the water-dimer interaction changes as PBE exchange is replaced by Fock exchange. At fixed orbitals the hybrid energy [see Eq.~\eqref{eq:hybrid_energy} or \eqref{eq:hybrid_energy_MF}] is linear in $\alpha$.
In a self-consistent calculation the cluster and fragment orbitals can each respond to $\alpha$. To see how this response affects individual energy terms, we compare each interaction-energy component $X_{\rm int}(\alpha)=X_{\rm dimer}(\alpha)-X_1(\alpha)-X_2(\alpha)$ with the straight line joining its endpoint values. Its deviation is
\begin{align} 
    \delta X_{\rm int}(\alpha) = X_{\rm int}(\alpha) -(1-\alpha)X_{\rm int}(0)-\alpha X_{\rm int}(1).
    \label{eq:deviation_energy}
\end{align}

A positive (negative) deviation means that the component lies above (under) its endpoint interpolation. The Hartree and external-potential contributions bend in opposite directions and largely cancel in the mean-field sum. The remaining curvature describes the response to exchange mixing within the hybrid family. Its magnitude alone does not establish the error relative to a reference interaction energy.

The three line styles also show how this response depends on basis size. The cc-pVTZ and cc-pVQZ mean-field curves nearly coincide, and cc-pVDZ preserves their shape with a somewhat larger deviation; nevertheless, the differences remain below 1 kcal/mol.
We use cc-pVDZ for the cluster survey to keep the coupled cluster calculations and inversions affordable.
This comparison tests the curvature for the neutral dimer.
A basis-dependent shift or linear trend disappears in Eq.~\eqref{eq:deviation_energy}, so the figure gives no estimate of that contribution to the absolute interaction energy.

\subsection{Reducing density errors through functional optimization for water}
\label{pure-water}

For each neutral water cluster, we seek the exchange fraction $\alpha_o$ that minimises the absolute mean-field interaction error relative to the CCSD-density reference. When the signed error crosses zero, that crossing identifies an optimum for this measure. Other properties of the density can still differ at the same exchange fraction.

\begin{figure}[!tbp]
    \centering
    \includegraphics[width=\linewidth]{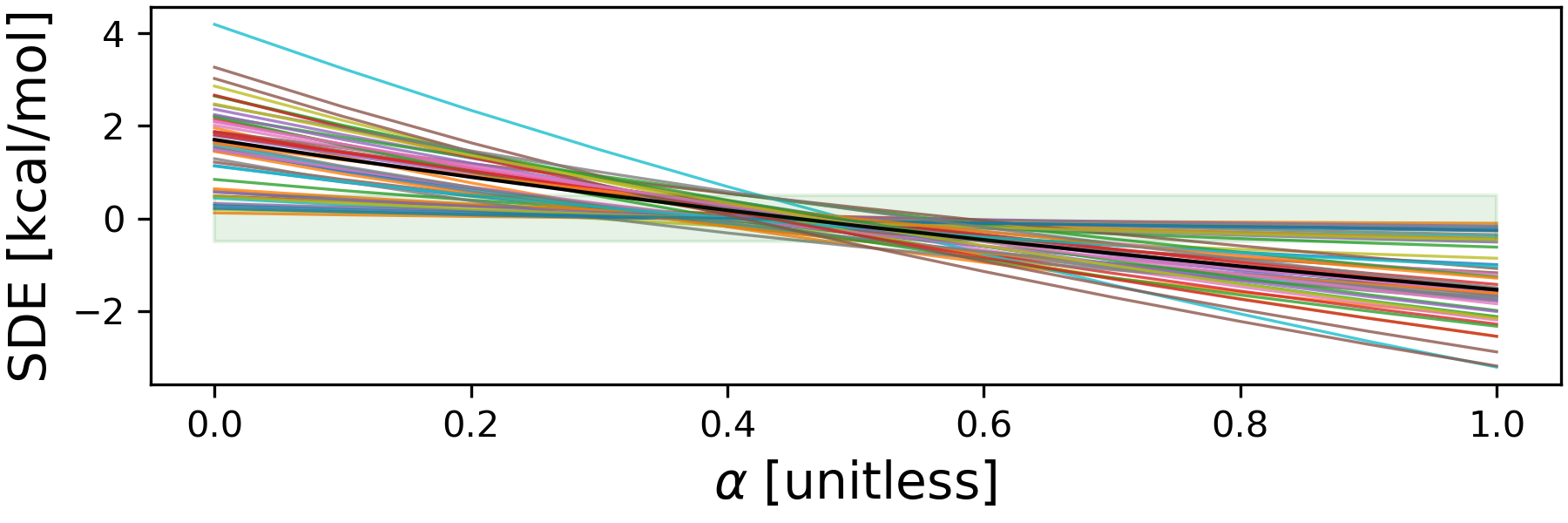}

    \caption{Signed density error [SDE; signed value of Eq.~\eqref{eqn:DensErr_alpha}] for fifty trimers (arbitrary order) versus $\alpha$. 
    Green shaded region indicates very small errors (within 0.5~kcal/mol).
    }
    \label{lineplot.png}
\end{figure}

Figure~\ref{alphadimer} shows the zero crossing for each geometry. Each blue point in the left plot represents a dimer, and each green point in the right plot represents a trimer.
Conveniently, Figure~\ref{lineplot.png} (to be discussed later) reveals that errors are smooth and nearly linear in $\alpha$; therefore, we can use linear interpolation to find the optimal $\alpha_o$.
According to the left plot of Figure~\ref{alphadimer}, most of the $\alpha_o$ values for dimers are in the range of 0 to 0.8. 
Insets show molecular structures of some random outliers and normal dimers, showing that $\alpha_o$ does not have an obvious connection to the arrangement of water molecules.
With adding another molecule and working on trimers we can see in the right plot of Figure~\ref{alphadimer} that the range of optimal $\alpha_o$s are almost all between 0.3 to 0.5, which is a more narrow range than for dimers with fewer outliers.
These differences suggest a systematic behavior in many-body systems with delocalization and intermolecular interactions. 

Figure~\ref{lineplot.png} shows changes in the signed density error [SDE, i.e. Eq.~\eqref{eqn:DensErr_alpha} without the absolute value] for different $\alpha$s. Each line shows a different trimer. The SDE depends strongly on $\alpha$ specially those lines with more slope.
An important feature of Figure~\ref{lineplot.png} is that all errors are within 0.5~kcal/mol (i.e. within the green shaded area) for $\alpha\approx 0.45$.
The fact that many different trimers behave similarly suggests that the optimal $\alpha$ can be transferable for water cluster too.

\begin{figure}[!tbp]
    \centering
    \includegraphics[width=\linewidth]{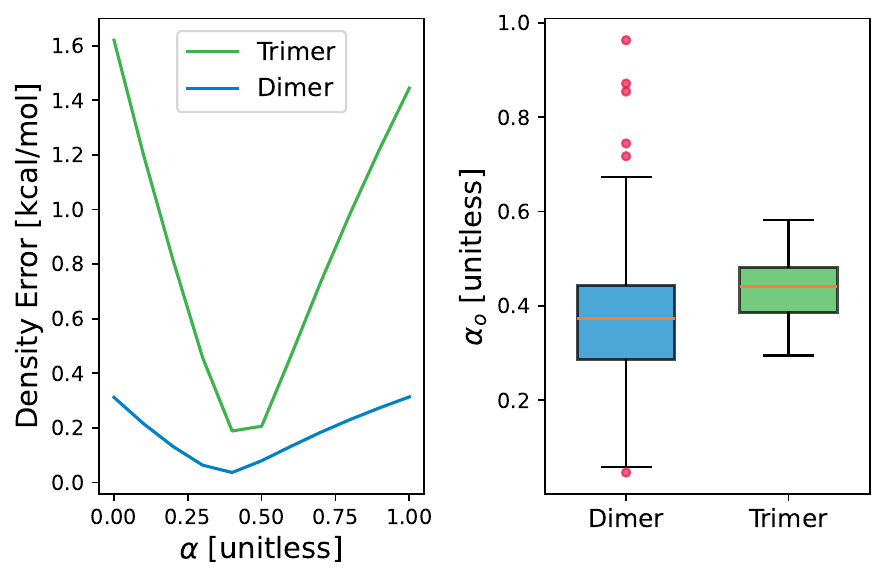}
    \caption{{\bf{Left}}: Density error [in kcal/mol; mean of Eq.~\eqref{eqn:DensErr_alpha}] versus $\alpha$ for dimers and trimers.
    \textbf{Right}: Box-and-whisker summary of the individual $\alpha_o$ values from Fig.~\ref{alphadimer}, shown here on the same scale for dimers (blue) and trimers (green).
    The orange line indicates the median of each distribution, and red points are outliers.}
    
    \label{meanabs_trimer_dimer.png}
\end{figure}

The two panels of Figure~\ref{meanabs_trimer_dimer.png} answer different questions. The left follows the error when one exchange fraction is applied to every geometry. The right summarises the distribution of the individual zero crossings plotted in Fig.~\ref{alphadimer}.
More precisely, the plot in the left panel shows the mean absolute density error for both dimers and trimers.
In this case, positive and negative errors cannot cancel each other.
Trimers are more sensitive to different $\alpha$ and errors increase much more rapidly.
Importantly, the figure reveals that both dimers and trimers have their minimum absolute mean-field error around the optimal value, $\alpha$=0.4. For trimers we have a stable area around 0.45 for $\alpha$.
The right panel shows the distribution of optimal $\alpha$s more clearly. Outliers in dimers are more dispersed compared to trimers.
The most optimal $\alpha$s are settled around 0.45.
Therefore, the use of 0.45 HF and 0.55 PBE provides the most optimal (in terms of density errors) functional for water molecules.

\subsection{Minimizing density and energy error in water and water-ion systems}

In the next step we investigate water-ion systems, Na$^+$(H$_2$O)$_n$ and Cl$^-$(H$_2$O)$_n$.
Paesani and collaborators in their perspective~\cite{paesani_single-ion_2026} on MB-nrg, show that a quantitative description of hydrated ions requires a comprehensive molecular framework that accounts for permanent electrostatics, many-body polarization, short-range quantum-mechanical effects arising from electron-density overlap, nuclear quantum effects, and collective solvent reorganization.
Ionic environments generate electrostatic fields.
The stronger the electrostatic field, the more density distribution and perturbation we have, and the more important an accurate description of polarization effects becomes.~\cite{palos_consistent_2023} 
Hydrated ion systems thus represent a more challenging case than neutral water.

From an electronic physics perspective, the local charge on ions influence electrons distributions in water and polarize water molecules.
Water molecules near ions experience an electrostatic field that can be substantially different in magnitude and direction from the field it would experience in neutral water.

Furthermore, the stronger the electrostatic field, the greater the perturbation in the electron density distribution and the more significant the polarization effects become.
In sodium-water clusters, the positive charge of ion sodium attracts the electrons in oxygen atom while electrostatically repelling the partially positively charged hydrogen atoms in the water molecule.
In the chloride-water clusters, the ion charge is negative and it interact with partially positive hydrogen atoms and negative oxygen atoms of water and change the surrounding electrostatic potential and electron density.
Crucially, the presence of ions (whether positive or negative) can lead to a substantial change in electron distributions, which must be captured by the DFA.


It follows that a DFA that gives a reasonable description of neutral water may not minimize the same errors for an ionic environment.
As discussed earlier in Subsection~\ref{delocalization-error}, conventional DFAs like PBE can suffer from delocalization errors, while HF exchange tends to favor a more localized electron density.
For the reasons discussed above, water-ion systems will be particularly sensitive to these effects, as electrons tend to spread or rearrange to accommodate the ion,
Indeed, we would expect the density produced by PBE (which delocalises the excess charge or hole) to give a larger density error in comparison to HF.

The water-ion (WI) systems are of form Na$^+$/Cl$^-$$($H$_2$O$)_n$ with $n=1$ or $2$ and a choice of Na$^+$ cation or Cl$^-$ anion.
The density error of each system can be described similarly to Eq.~\eqref{eqn:DensErr_alpha} but using,
\begin{align}
    \Delta\DensErr[\text{WI}]^{\alpha}
    :=&
    \big|\text{MFErr}_{\text{WI}}^{\alpha}
    - \sum_{k=1}^n\text{MFErr}_{\text{(H$_2$O)$_k$}}^{\alpha}
    \nonumber\\&
    - \text{MFErr}_{\text{Na$^+$/Cl$^-$}}^{\alpha}
    \big|
    \label{eqn:DensErr-WI}
\end{align}
to accommodate the ion.
As with the case of neutral water, we can find an optimal $\alpha_o$ for each cluster -- or averaged over multiple clusters -- for which the density error is minimal.

\begin{figure}[!tbp]
    \centering
    \includegraphics[width=\linewidth]{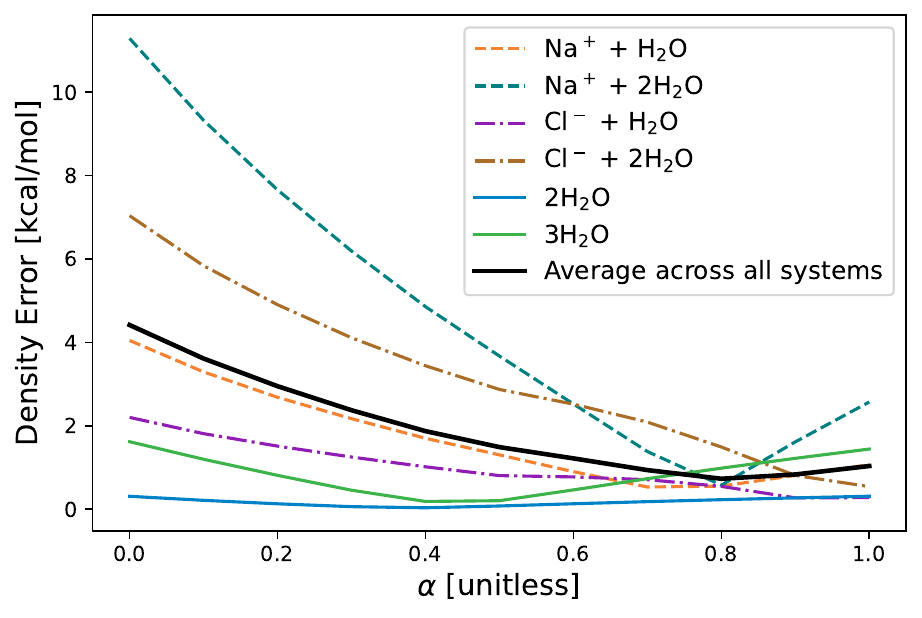}
    \caption{Density error [in kcal/mol; mean of Eqs~\eqref{eqn:DensErr_alpha},\eqref{eqn:DensErr-WI}] for water and water-ion systems, as a function of HF exchange fraction $\alpha$.
    Blue and green solid lines correspond to the pure dimer and trimer water molecules, orange and teal dashed lines to the water monomers and dimers in the presence of a Na$^+$ ion; and purple and brown dash–dotted lines to water monomers and dimers in the presence of a Cl$^-$ ion.
    }
    \label{Na/Cl/H2O}
\end{figure}

Figure~\ref{Na/Cl/H2O} reveals that density errors are much greater in WI systems (monomers and dimers of water near Na$^+$ and Cl$^-$) than in neutral water (dimers and trimers).
The water-Na$^+$ systems have larger errors and higher sensitivity to $\alpha$ than the water-Cl$^-$ systems.
This behavior can be readily understood through a simple physical argument: Na$^+$ is smaller and Cl$^-$ is bigger.
It follows from $\varepsilon \propto \frac{|q|}{r^2}$ that Na$^+$ therefore creates a stronger electric field, $\varepsilon$, and stronger polarization in water.
In both cases, adding an additional water molecule increases the error and optimal $\alpha_o$.
We speculate that this reflects the impact of higher-order contributions from polarization in the water molecules.

The mean absolute density error across the six classes reaches its lowest plotted value near $\alpha=0.8$ where its value is close to 1~kcal/mol.
Neutral water on its own favours a smaller fraction, near $\alpha=0.4$--$0.45$ (Sec.~\ref{pure-water}); but Figure~\ref{Na/Cl/H2O} shows that errors are nearly always smaller than for ions.

\subsection{The trade-off between electron density and energy accuracy in water and water-ion systems}

The total interaction energy also contains exchange and correlation [Eq.~\eqref{eq:hybrid_energy_MF}] energy terms, which depend on $\alpha$ via the hybrid approximation.
Errors in those terms can offset or reinforce the mean-field error.
We therefore compare both quantities for the same clusters and exchange fractions.~\cite{kim_analyzing_2026}

\begin{figure}[!tbp]
    \centering
    \includegraphics[width=\linewidth]{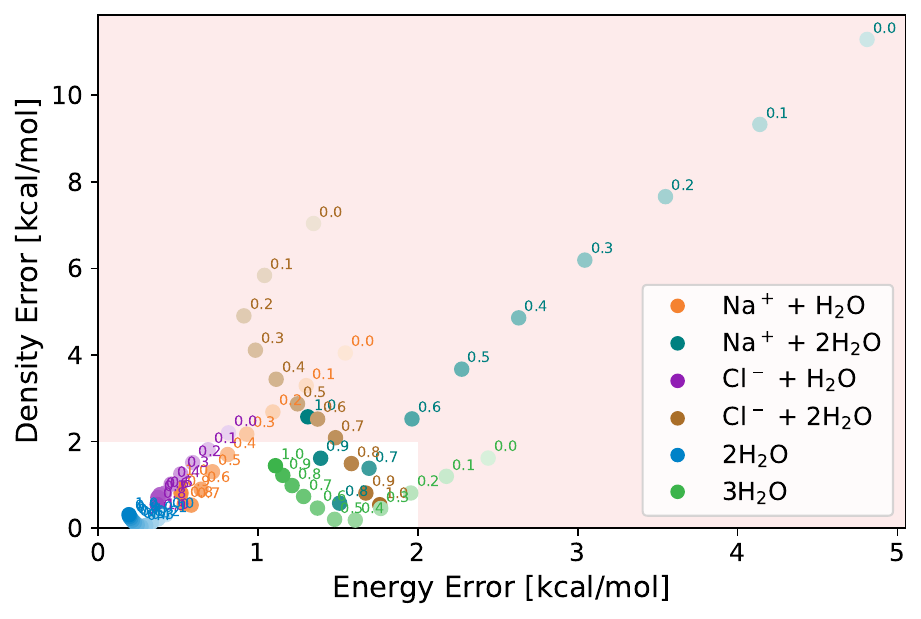}
    \caption{Density error [mean of Eqs~\eqref{eqn:DensErr_alpha},\eqref{eqn:DensErr-WI}] versus energy error [mean absolute energy error], both shown in kcal/mol.
    Results shown for six water and water-ion molecular systems (Na$^+$+H$_2$O in orange, Na$^+$+2H$_2$O in teal, Cl$^-$+H$_2$O in purple, Cl$^-$+2H$_2$O in brown, 2H$_2$O in blue, and 3H$_2$O in green). 
    Each set of points corresponds to a density functional approximation (DFA) with an HF exchange fraction ranging from 0 to 1, with $\alpha=0$ (lightest shade) corresponding to PBE and $\alpha=1$ (darkest shade) corresponding to HF.}
  \label{EnergyError_DensityError}
\end{figure}

Figure~\ref{EnergyError_DensityError} shows density error [specifically, means of Eqs~\eqref{eqn:DensErr_alpha} and/or \eqref{eqn:DensErr-WI}] versus its counterpart energy error
\begin{align}
    \Delta\text{Energy Error}[\text{WI}]^{\alpha}
    := |\Delta E_{\text{WI}}^{\alpha} - \Delta E_{\text{WI}}^{\text{ref}}|
    \label{Energy Error}
\end{align}
for each geometry. Figure~\ref{EnergyError_DensityError} reports the mean of this absolute error over the geometries in each of the six cluster classes.
Reference (ref) energy calculations follow the Weizmann2\cite{Martin1999W1W2} benchmark protocol, which combines complete basis set extrapolated CCSD and CCSD(T) correlation energy with perturbative triple-excitation.
The different points (and annotations thereon) represent different values of $\alpha$.
The figure thereby conveys the sensitivity of \emph{both} kinds of errors to the fraction of HF exchange.

The white square in Figure~\ref{EnergyError_DensityError} marks a common threshold of 2~kcal/mol for each of the two class-averaged absolute errors. All six classes lie inside the square at $\alpha=0.8$ and $0.9$. At $\alpha=1$, the mean-field error of Na$^+$(H$_2$O)$_2$ rises to about 2.6~kcal/mol.

Critically, Figure~\ref{EnergyError_DensityError} reveals that hybrid functionals with higher $\alpha\gtrapprox 0.8$ fraction can model \emph{all} tested systems to reasonable accuracy.
The shared threshold does somewhat obscure a cost for neutral water: increasing $\alpha$ from 0.4 to 0.8 increases interaction errors from about 0.2 to 1.0 kcal/mol.
However, over the same interval the mean-field error for Na$^+$(H$_2$O)$_2$ falls from about 4.9 to 0.6 kcal/mol.
The benefits and costs of using a higher $\alpha$ are therefore somewhat system and property dependent.

\section{Conclusions}

In this work, we investigated errors in hybrid density functionals for water monomers, dimers and trimers on their own and with ions (Na$^+$ and Cl$^-$), with an emphasis on the quality of densities.
We focus our attention on errors in the mean-field energy\cite{gould_step_2023} [Eq.~\eqref{eqn:DensErr}] as a measure of the quality of densities.
We explore how variations in hybrid approximations based on PBE -- specifically the dependence on the HF fraction $\alpha$ -- influence the quality of density errors.
Our work complements existing strategies that focus on the quality of energies.

Based on our result for neutral water, we see that mean-field errors are minimized across dimer and trimer systems for $\alpha_o\approx 0.45$, higher than typical values used in popular DFAs like PBE0 and B3LYP.
The distribution of $\alpha_o$ values is narrower for trimers than for dimers, with fewer outliers, suggesting that the mean-field error becomes less sensitive as additional water molecules and many-body interactions are introduced.

In water-ion systems, sensitivity to $\alpha_o$ (see Figure~\ref{Na/Cl/H2O}) reflects the charged electrostatic environment; and the presence of Na$^+$ (especially) and Cl$^-$ increases the sensitivity of the mean-field error to $\alpha$.
This behavior highlights the importance of the electron-density distribution and polarization in ionic environments. 

On the exchange grid tested, $\alpha=0.8$ and $0.9$ bring both class-averaged errors below 2~kcal/mol for all six cluster classes. These fractions reduce the mean-field error for the hydrated ions relative to the neutral-water optimum, while increasing it for water dimers and trimers. The choice of exchange fraction therefore depends on the accuracy required for water--water as well as ion--water interactions.

A limitation of the present work is that we tested systems only up to trimers (for neutral water) or dimers (with ions) of water molecules.
Evidence (see Figure \ref{meanabs_trimer_dimer.png}) seems to support the case that trimers are an effective termination point for a cluster expansion.
However, direct tests of larger clusters would help to pinpoint many-body effects and these should be pursued in future works.

Looking forward, it is important to extend analysis of density errors to more varied systems.
Especially, it would be useful to apply similar analysis to ionic liquid solvents to minimize their density (and energy) errors and thereby improve solute-in-solvent calculations.
Obtaining CCSD densities does, however, become challenging as system-size increase.
Another promising direction is the application of similar techniques to other types of DFAs, like meta-GGAs~\cite{Staroverov2003TPSS} and range-separated hybrids.~\cite{Yanai2004CAMB3LYP} 
Systematic analysis of density errors, as done here or via related measures, can help to pin down the source of errors and thereby offer mitigation strategies.

\acknowledgments

The authors gratefully acknowledge Griffith University for valuable support throughout this work. Computational resources were provided by the National Computational Merit Allocation Scheme (NCMAS), project sp13, and the Queensland Cyber Infrastructure Foundation (QCIF).
TG and MT acknowledge support from Australian Research Council Grant FT210100663.
The authors thank these facilities for their support and access to the computational resources required for this research.

\section*{REFERENCES}
\bibliographystyle{unsrt}
\bibliography{references}

@Article{dawson_density_2022,
  author     = {Dawson, William and Degomme, Augustin and Stella, Martina and Nakajima, Takahito and Ratcliff, Laura E. and Genovese, Luigi},
  journal    = {WIREs Comput. Mol. Sci.},
  title      = {Density functional theory calculations of large systems: {Interplay} between fragments, observables, and computational complexity},
  year       = {2022},
  issn       = {1759-0876, 1759-0884},
  month      = may,
  number     = {3},
  pages      = {e1574},
  volume     = {12},
  doi        = {10.1002/wcms.1574},
  fjournal   = {WIREs Computational Molecular Science},
  language   = {en},
  shorttitle = {Density functional theory calculations of large systems},
  urldate    = {2024-08-25},
}

@Article{garrick_exact_2020,
  author   = {Garrick, Rachel and Natan, Amir and Gould, Tim and Kronik, Leeor},
  journal  = {Phys. Rev. X},
  title    = {Exact {Generalized} {Kohn}-{Sham} {Theory} for {Hybrid} {Functionals}},
  year     = {2020},
  issn     = {2160-3308},
  month    = may,
  number   = {2},
  pages    = {021040},
  volume   = {10},
  doi      = {10.1103/PhysRevX.10.021040},
  fjournal = {Physical Review X},
  language = {en},
  urldate  = {2026-08-24},
}

@Article{monserrat_liquid_2020,
  author   = {Monserrat, Bartomeu and Brandenburg, Jan Gerit and Engel, Edgar A. and Cheng, Bingqing},
  journal  = {Nat. Commun.},
  title    = {Liquid water contains the building blocks of diverse ice phases},
  year     = {2020},
  issn     = {2041-1723},
  month    = nov,
  number   = {1},
  pages    = {5757},
  volume   = {11},
  doi      = {10.1038/s41467-020-19606-y},
  fjournal = {Nature Communications},
  language = {en},
  url      = {https://www.nature.com/articles/s41467-020-19606-y},
  urldate  = {2026-08-24},
}

@Article{palos_consistent_2023,
  author   = {Palos, Etienne and Caruso, Alessandro and Paesani, Francesco},
  journal  = {J. Chem. Phys.},
  title    = {Consistent density functional theory-based description of ion hydration through density-corrected many-body representations},
  year     = {2023},
  issn     = {0021-9606, 1089-7690},
  month    = nov,
  number   = {18},
  pages    = {181101},
  volume   = {159},
  doi      = {10.1063/5.0174577},
  fjournal = {The Journal of Chemical Physics},
  language = {en},
  url      = {https://pubs.aip.org/jcp/article/159/18/181101/2920728/Consistent-density-functional-theory-based},
  urldate  = {2026-08-25},
}

@Article{nam_measuring_2020,
  author    = {Nam, Seungsoo and Song, Suhwan and Sim, Eunji and Burke, Kieron},
  journal   = {J. Chem. Theory Comput.},
  title     = {Measuring {Density}-{Driven} {Errors} {Using} {Kohn}--{Sham} {Inversion}},
  year      = {2020},
  issn      = {1549-9618, 1549-9626},
  month     = aug,
  number    = {8},
  pages     = {5014--5023},
  volume    = {16},
  copyright = {https://doi.org/10.15223/policy-029},
  doi       = {10.1021/acs.jctc.0c00391},
  fjournal  = {Journal of Chemical Theory and Computation},
  language  = {en},
  urldate   = {2026-08-24},
}

@Misc{duignan_liquid_2021,
  author    = {Duignan, Timothy},
  month     = oct,
  title     = {Liquid water simulation using hydrogen bond corrected {SCAN} and neural network potentials.},
  year      = {2021},
  copyright = {https://creativecommons.org/licenses/by-nc-nd/4.0/},
  doi       = {10.26434/chemrxiv-2021-7jxpq-v2},
  language  = {en},
  urldate   = {2026-08-21},
}

@Article{palos_density_2022,
  author   = {Palos, Etienne and Lambros, Eleftherios and Dasgupta, Saswata and Paesani, Francesco},
  journal  = {J. Chem. Phys.},
  title    = {Density functional theory of water with the machine-learned {DM21} functional},
  year     = {2022},
  issn     = {0021-9606, 1089-7690},
  month    = apr,
  number   = {16},
  pages    = {161103},
  volume   = {156},
  doi      = {10.1063/5.0090862},
  fjournal = {The Journal of Chemical Physics},
  language = {en},
  url      = {https://pubs.aip.org/jcp/article/156/16/161103/2841021/Density-functional-theory-of-water-with-the},
  urldate  = {2026-08-25},
}

@Article{lu_development_2024,
  author     = {Lu, Ming-Zhu and Loh, Teck-Peng},
  journal    = {Accounts Chem. Res.},
  title      = {Development and {Applications} of {Water}-{Compatible} {Reactions}: {A} {Journey} to {Be} {Continued}},
  year       = {2024},
  issn       = {0001-4842, 1520-4898},
  month      = jan,
  number     = {1},
  pages      = {70--92},
  volume     = {57},
  copyright  = {https://doi.org/10.15223/policy-029},
  doi        = {10.1021/acs.accounts.3c00555},
  fjournal   = {Accounts of Chemical Research},
  language   = {en},
  shorttitle = {Development and {Applications} of {Water}-{Compatible} {Reactions}},
  urldate    = {2026-08-27},
}

@Article{kaplan_predictive_2023,
  author    = {Kaplan, Aaron D. and Levy, Mel and Perdew, John P.},
  journal   = {Annu. Rev. Phys. Chem.},
  title     = {The {Predictive} {Power} of {Exact} {Constraints} and {Appropriate} {Norms} in {Density} {Functional} {Theory}},
  year      = {2023},
  issn      = {0066-426X, 1545-1593},
  month     = apr,
  number    = {1},
  pages     = {193--218},
  volume    = {74},
  copyright = {http://creativecommons.org/licenses/by/4.0/},
  doi       = {10.1146/annurev-physchem-062422-013259},
  fjournal  = {Annual Review of Physical Chemistry},
  language  = {en},
  urldate   = {2026-08-24},
}

@Article{perdew_self-interaction_1981,
  author    = {Perdew, J. P. and Zunger, Alex},
  journal   = {Phys. Rev. B},
  title     = {Self-interaction correction to density-functional approximations for many-electron systems},
  year      = {1981},
  issn      = {0163-1829},
  month     = may,
  number    = {10},
  pages     = {5048--5079},
  volume    = {23},
  copyright = {http://link.aps.org/licenses/aps-default-license},
  doi       = {10.1103/PhysRevB.23.5048},
  fjournal  = {Physical Review B},
  language  = {en},
  urldate   = {2026-08-26},
}

@Article{song_extending_2023,
  author   = {Song, Suhwan and Vuckovic, Stefan and Kim, Youngsam and Yu, Hayoung and Sim, Eunji and Burke, Kieron},
  journal  = {Nat. Commun.},
  title    = {Extending density functional theory with near chemical accuracy beyond pure water},
  year     = {2023},
  issn     = {2041-1723},
  month    = feb,
  number   = {1},
  pages    = {799},
  volume   = {14},
  doi      = {10.1038/s41467-023-36094-y},
  fjournal = {Nature Communications},
  language = {en},
  url      = {https://www.nature.com/articles/s41467-023-36094-y},
  urldate  = {2026-08-22},
}

@Misc{luise_accurate_2025,
  author        = {Luise, Giulia and Huang, Chin-Wei and Vogels, Thijs and Kooi, Derk P. and Ehlert, Sebastian and Lanius, Stephanie and Giesbertz, Klaas J. H. and Karton, Amir and Gunceler, Deniz and Battaglia, Stefano and Simm, Gregor N. C. and Szab{\'{o}}, P. Bern{\'{a}}t and Stanley, Megan and Bruinsma, Wessel P. and Huang, Lin and Wei, Xinran and Torres, Jos{\'{e}} Garrido and Katbashev, Abylay and Zavaleta, Rodrigo Chavez and M{\'{a}}t{\'{e}}, B{\'{a}}lint and Kaba, S{\'{e}}kou-Oumar and Sordillo, Roberto and Chen, Yingrong and Williams-Young, David B. and Bishop, Christopher M. and Hermann, Jan and Berg, Rianne van den and Gori-Giorgi, Paola},
  note          = {Version Number: 6},
  title         = {Accurate and scalable exchange-correlation with deep learning},
  year          = {2025},
  archiveprefix = {arxiv},
  copyright     = {arXiv.org perpetual, non-exclusive license},
  doi           = {10.48550/ARXIV.2506.14665},
  eprint        = {2506.14665},
  publisher     = {arXiv},
}

@Article{duignan_born_2020,
  author   = {Duignan, Timothy T. and Zhao, X. S.},
  journal  = {Phys. Chem. Chem. Phys.},
  title    = {The {Born} model can accurately describe electrostatic ion solvation},
  year     = {2020},
  issn     = {1463-9076, 1463-9084},
  number   = {43},
  pages    = {25126--25135},
  volume   = {22},
  doi      = {10.1039/D0CP04148C},
  fjournal = {Physical Chemistry Chemical Physics},
  language = {en},
  url      = {https://pubs.rsc.org/cp/article/22/43/25126-25135/680566},
  urldate  = {2026-08-27},
}

@Article{paesani_potentials_2026,
  author     = {Paesani, Francesco and Rashmi, Richa and Agnew, Henry and Zhu, Xuanyu and Bull-Vulpe, Ethan F. and Zhou, Ruihan},
  journal    = {Annu. Rev. Phys. Chem.},
  title      = {From {Potentials} to {Properties}: {Data}-{Driven} {Many}-{Body} {Simulations} of {Water} and {Aqueous} {Systems}},
  year       = {2026},
  issn       = {0066-426X, 1545-1593},
  month      = apr,
  number     = {1},
  pages      = {321--343},
  volume     = {77},
  copyright  = {https://creativecommons.org/licenses/by-nc-nd/4.0},
  doi        = {10.1146/annurev-physchem-082423-115133},
  fjournal   = {Annual Review of Physical Chemistry},
  language   = {en},
  shorttitle = {From {Potentials} to {Properties}},
  urldate    = {2026-08-24},
}

@Article{mardirossian_b97x-v_2014,
  author     = {Mardirossian, Narbe and Head-Gordon, Martin},
  journal    = {Phys. Chem. Chem. Phys.},
  title      = {$\omega${B97X}-{V}: {A} 10-parameter, range-separated hybrid, generalized gradient approximation density functional with nonlocal correlation, designed by a survival-of-the-fittest strategy},
  year       = {2014},
  issn       = {1463-9076, 1463-9084},
  number     = {21},
  pages      = {9904},
  volume     = {16},
  doi        = {10.1039/c3cp54374a},
  fjournal   = {Physical Chemistry Chemical Physics},
  language   = {en},
  shorttitle = {$\omega${B97X}-{V}},
  url        = {https://pubs.rsc.org/cp/article/16/21/9904-9924/397565},
  urldate    = {2026-08-24},
}

@Article{zhuang_machine_2025,
  author    = {Zhuang, Yuan and Gu, Yonghao and Zhang, Beini and Wu, Jiang and Chen, Guanhua},
  journal   = {JACS Au},
  title     = {Machine {Learning} {Accurate} {Exchange}--{Correlation} {Potentials} for {Reducing} {Delocalization} {Error} in {Density} {Functional} {Theory}},
  year      = {2025},
  issn      = {2691-3704, 2691-3704},
  month     = aug,
  number    = {8},
  pages     = {4002--4010},
  volume    = {5},
  copyright = {https://creativecommons.org/licenses/by-nc-nd/4.0/},
  doi       = {10.1021/jacsau.5c00632},
  language  = {en},
  urldate   = {2026-08-25},
}

@Article{cukrowski_allbody_2024,
  author   = {Cukrowski, Ignacy and Zaaiman, St{\'{e}}fan and Hussain, Shahnawaz and De Lange, Jurgens H.},
  journal  = {J. Comput. Chem.},
  title    = {All-body concept and quantified limits of cooperativity and related effects in homodromic cyclic water clusters from a molecular-wide and electron density-based approach},
  year     = {2024},
  issn     = {0192-8651, 1096-987X},
  month    = dec,
  number   = {32},
  pages    = {2812--2824},
  volume   = {45},
  doi      = {10.1002/jcc.27489},
  fjournal = {Journal of Computational Chemistry},
  language = {en},
  urldate  = {2026-08-27},
}

@Article{kim_analyzing_2026,
  author     = {Kim, Sehun and Lee, Do-gyeong and Kim, Gyumin and Kim, Youngsam and Sogal, Mihira and Crisostomo, Steven and Burke, Kieron and Sim, Eunji},
  journal    = {J. Chem. Phys.},
  title      = {Analyzing density-driven errors: {Principles} and pitfalls},
  year       = {2026},
  issn       = {0021-9606, 1089-7690},
  month      = feb,
  number     = {6},
  pages      = {064106},
  volume     = {164},
  doi        = {10.1063/5.0303445},
  fjournal   = {The Journal of Chemical Physics},
  language   = {en},
  shorttitle = {Analyzing density-driven errors},
  url        = {https://pubs.aip.org/jcp/article/164/6/064106/3379011/Analyzing-density-driven-errors-Principles-and},
  urldate    = {2026-08-29},
}

@Article{kaplan_how_2024,
  author    = {Kaplan, Aaron D. and Shahi, Chandra and Sah, Raj K. and Bhetwal, Pradeep and Kanungo, Bikash and Gavini, Vikram and Perdew, John P.},
  journal   = {J. Chem. Theory Comput.},
  title     = {How {Does} {HF}-{DFT} {Achieve} {Chemical} {Accuracy} for {Water} {Clusters}?},
  year      = {2024},
  issn      = {1549-9618, 1549-9626},
  month     = jul,
  number    = {13},
  pages     = {5517--5527},
  volume    = {20},
  copyright = {https://doi.org/10.15223/policy-029},
  doi       = {10.1021/acs.jctc.4c00560},
  fjournal  = {Journal of Chemical Theory and Computation},
  language  = {en},
  urldate   = {2026-08-29},
}

@Misc{paesani_single-ion_2026,
  author   = {Paesani, Francesco and Saha, Suman and Rashmi, Richa and Agnew, Henry and Zhu, Xuanyu and Zhou, Olivia},
  month    = sep,
  title    = {Single-{Ion} {Hydration} {Through} the {Lens} of {Data}-{Driven} {Many}-{Body} {Potentials}},
  year     = {2026},
  doi      = {10.26434/chemrxiv.15008896/v1},
  language = {en},
  urldate  = {2026-10-20},
}

@Article{di_pino_water_2023,
  author   = {Di Pino, Solana and Perez Sirkin, Yamila A. and Morzan, Uriel N. and S{\'{a}}nchez, Ver{\'{o}}nica M. and Hassanali, Ali and Scherlis, Damian A.},
  journal  = {Angew. Chem. Int. Ed.},
  title    = {Water {Self}-{Dissociation} is {Insensitive} to {Nanoscale} {Environments}},
  year     = {2023},
  issn     = {1433-7851, 1521-3773},
  month    = aug,
  number   = {34},
  pages    = {e202306526},
  volume   = {62},
  doi      = {10.1002/anie.202306526},
  fjournal = {Angewandte Chemie International Edition},
  language = {en},
  urldate  = {2026-10-22},
}

@Article{villard2024structure,
  author   = {Villard, Justin and Bircher, Martin P. and Rothlisberger, Ursula},
  journal  = {Chem. Sci.},
  title    = {Structure and dynamics of liquid water from ab initio simulations: adding Minnesota density functionals to Jacob's ladder},
  year     = {2024},
  pages    = {4434--4451},
  volume   = {15},
  doi      = {10.1039/D3SC05828J},
  fjournal = {Chemical Science},
}

@Article{paesani2026potentials,
  author   = {Paesani, Francesco and Rashmi, Richa and Agnew, Henry and Zhu, Xuanyu and Bull-Vulpe, Ethan F. and Zhou, Ruihan},
  journal  = {Annu. Rev. Phys. Chem.},
  title    = {From Potentials to Properties: Data-Driven Many-Body Simulations of Water and Aqueous Systems},
  year     = {2026},
  pages    = {321--343},
  volume   = {77},
  doi      = {10.1146/annurev-physchem-082423-115133},
  fjournal = {Annual Review of Physical Chemistry},
}

@Article{zhang2025electrolytes,
  author   = {Zhang, Junji and Pagotto, Joshua and Gould, Tim and Duignan, Timothy T.},
  journal  = {Mach. Learn.: Sci. Technol.},
  title    = {Scalable and accurate simulation of electrolyte solutions with quantum chemical accuracy},
  year     = {2025},
  number   = {1},
  pages    = {015053},
  volume   = {6},
  doi      = {10.1088/2632-2153/adaf76},
  fjournal = {Machine Learning: Science and Technology},
}

@Article{Sim2022DensityCorrectedDFT,
  author   = {Sim, Eunji and Song, Suhwan and Vuckovic, Stefan and Burke, Kieron},
  journal  = {JACS},
  title    = {Improving Results by Improving Densities: Density-Corrected Density Functional Theory},
  year     = {2022},
  number   = {15},
  pages    = {6625--6639},
  volume   = {144},
  doi      = {10.1021/jacs.1c11506},
  fjournal = {Journal of the American Chemical Society},
}

@Article{Duignan2020SolvationStructure,
  author   = {Duignan, Timothy T. and Mundy, Christopher J. and Schenter, Gregory K. and Zhao, X. S.},
  journal  = {J. Chem. Theory Comput.},
  title    = {Method for Accurately Predicting Solvation Structure},
  year     = {2020},
  number   = {8},
  pages    = {5401--5409},
  volume   = {16},
  doi      = {10.1021/acs.jctc.0c00300},
  fjournal = {Journal of Chemical Theory and Computation},
}

@Article{Bremond2026ContemporaryDFT,
  author   = {Br{\'e}mond, E. and P{\'e}rez-Jim{\'e}nez, A. J. and Adamo, C. and Sancho-Garc{\'i}a, J. C.},
  journal  = {Phys. Chem. Chem. Phys.},
  title    = {Contemporary {DFT}: Learning from Traditional and Recent Trends for the Development and Assessment of Accurate Exchange--Correlation Functionals},
  year     = {2026},
  number   = {6},
  pages    = {3779--3796},
  volume   = {28},
  doi      = {10.1039/D5CP03373J},
  fjournal = {Physical Chemistry Chemical Physics},
}

@Article{Seidl1996GKS,
  author   = {Seidl, A. and G{\"o}rling, A. and Vogl, P. and Majewski, J. A. and Levy, M.},
  journal  = {Phys. Rev. B},
  title    = {Generalized {Kohn--Sham} Schemes and the Band-Gap Problem},
  year     = {1996},
  number   = {7},
  pages    = {3764--3774},
  volume   = {53},
  doi      = {10.1103/PhysRevB.53.3764},
  fjournal = {Physical Review B},
}

@Article{GorlingLevy1997Hybrid,
  author   = {G{\"o}rling, A. and Levy, M.},
  journal  = {J. Chem. Phys.},
  title    = {Hybrid Schemes Combining the {Hartree--Fock} Method and Density-Functional Theory: Underlying Formalism and Properties of Correlation Functionals},
  year     = {1997},
  number   = {7},
  pages    = {2675--2680},
  volume   = {106},
  doi      = {10.1063/1.473369},
  fjournal = {The Journal of Chemical Physics},
}

@Article{Bryenton2022,
  author   = {Bryenton, Kyle R. and Adeleke, Adebayo A. and Dale, Stephen G. and Johnson, Erin R.},
  journal  = {WIREs Comput. Mol. Sci.},
  title    = {Delocalization Error: The Greatest Outstanding Challenge in Density-Functional Theory},
  year     = {2022},
  doi      = {10.1002/wcms.1631},
  fjournal = {WIREs Computational Molecular Science},
  ranking  = {rank4},
}

@Article{Schmidt2016SelfInteraction,
  author   = {Schmidt, Tobias and K{\"u}mmel, Stephan},
  journal  = {Phys. Rev. B},
  title    = {One- and many-electron self-interaction error in local and global hybrid functionals},
  year     = {2016},
  number   = {16},
  pages    = {165120},
  volume   = {93},
  doi      = {10.1103/PhysRevB.93.165120},
  fjournal = {Physical Review B},
}

@Article{Sim2022DCDT,
  author   = {Sim, Eunji and Song, Suhwan and Vuckovic, Stefan and Burke, Kieron},
  journal  = {JACS},
  title    = {Improving Results by Improving Densities: Density-Corrected Density Functional Theory},
  year     = {2022},
  number   = {15},
  pages    = {6625--6639},
  volume   = {144},
  doi      = {10.1021/jacs.1c11506},
  fjournal = {Journal of the American Chemical Society},
}

@Article{Goerigk2017GMTKN55,
  author   = {Goerigk, Lars and Hansen, Andreas and Bauer, Christoph and Ehrlich, Stephan and Najibi, Asim and Grimme, Stefan},
  journal  = {Phys. Chem. Chem. Phys.},
  title    = {A Look at the Density Functional Theory Zoo with the Advanced {GMTKN55} Database for General Main Group Thermochemistry, Kinetics and Noncovalent Interactions},
  year     = {2017},
  number   = {48},
  pages    = {32184--32215},
  volume   = {19},
  doi      = {10.1039/C7CP04913G},
  fjournal = {Physical Chemistry Chemical Physics},
}

@Article{Mardirossian2017MGCDB84,
  author   = {Mardirossian, Narbe and Head-Gordon, Martin},
  journal  = {Mol. Phys.},
  title    = {Thirty Years of Density Functional Theory in Computational Chemistry: An Overview and Extensive Assessment of 200 Density Functionals},
  year     = {2017},
  number   = {19},
  pages    = {2315--2372},
  volume   = {115},
  doi      = {10.1080/00268976.2017.1333644},
  fjournal = {Molecular Physics},
}

@Article{Liang2025GSCDB137,
  author   = {Liang, Jiashu and Head-Gordon, Martin},
  journal  = {J. Chem. Theory Comput.},
  title    = {Gold-Standard Chemical Database 137 ({GSCDB137}): A Diverse Set of Accurate Energy Differences for Assessing and Developing Density Functionals},
  year     = {2025},
  number   = {24},
  pages    = {12601--12621},
  volume   = {21},
  doi      = {10.1021/acs.jctc.5c01380},
  fjournal = {Journal of Chemical Theory and Computation},
}

@Article{HohenbergKohn1964,
  author   = {Hohenberg, Pierre and Kohn, Walter},
  journal  = {Phys. Rev.},
  title    = {Inhomogeneous Electron Gas},
  year     = {1964},
  number   = {3B},
  pages    = {B864--B871},
  volume   = {136},
  doi      = {10.1103/PhysRev.136.B864},
  fjournal = {Physical Review},
}

@Article{KohnSham1965,
  author   = {Kohn, Walter and Sham, Lu Jeu},
  journal  = {Phys. Rev.},
  title    = {Self-Consistent Equations Including Exchange and Correlation Effects},
  year     = {1965},
  number   = {4A},
  pages    = {A1133--A1138},
  volume   = {140},
  doi      = {10.1103/PhysRev.140.A1133},
  fjournal = {Physical Review},
}

@Article{janesko_reducing_2017,
  author   = {Janesko, Benjamin G.},
  journal  = {Phys. Chem. Chem. Phys.},
  title    = {Reducing density-driven error without exact exchange},
  year     = {2017},
  pages    = {4793--4801},
  volume   = {19},
  doi      = {10.1039/C6CP08108H},
  fjournal = {Physical Chemistry Chemical Physics},
}

@Article{Torii2022SVDWater,
  author   = {Torii, Hajime},
  journal  = {RSC Adv.},
  title    = {Singular value decomposition analysis of the electron density changes occurring upon electrostatic polarization of water},
  year     = {2022},
  number   = {5},
  pages    = {2564--2573},
  volume   = {12},
  doi      = {10.1039/D1RA06649H},
  fjournal = {RSC Advances},
}

@Article{Han2021WaterCharges,
  author   = {Han, Bowen and Isborn, Christine M. and Shi, Liang},
  journal  = {J. Chem. Theory Comput.},
  title    = {Determining Partial Atomic Charges for Liquid Water: Assessing Electronic Structure and Charge Models},
  year     = {2021},
  number   = {2},
  pages    = {889--901},
  volume   = {17},
  doi      = {10.1021/acs.jctc.0c01102},
  fjournal = {Journal of Chemical Theory and Computation},
}

@Article{Martin1999W1W2,
  author   = {Martin, Jan M. L. and de Oliveira, G.},
  journal  = {J. Chem. Phys.},
  title    = {Towards Standard Methods for Benchmark Quality Ab Initio Thermochemistry---W1 and W2 Theory},
  year     = {1999},
  number   = {5},
  pages    = {1843--1856},
  volume   = {111},
  doi      = {10.1063/1.479454},
  fjournal = {The Journal of Chemical Physics},
}

@Article{Staroverov2003TPSS,
  author   = {Staroverov, Viktor N. and Scuseria, Gustavo E. and Tao, Jianmin and Perdew, John P.},
  journal  = {J. Chem. Phys.},
  title    = {Comparative Assessment of a New Nonempirical Density Functional: Molecules and Hydrogen-Bonded Complexes},
  year     = {2003},
  number   = {23},
  pages    = {12129--12137},
  volume   = {119},
  doi      = {10.1063/1.1626543},
  fjournal = {The Journal of Chemical Physics},
}

@Article{Yanai2004CAMB3LYP,
  author   = {Yanai, Takeshi and Tew, David P. and Handy, Nicholas C.},
  journal  = {Chem. Phys. Lett.},
  title    = {A New Hybrid Exchange-Correlation Functional Using the Coulomb-Attenuating Method (CAM-B3LYP)},
  year     = {2004},
  number   = {1--3},
  pages    = {51--57},
  volume   = {393},
  doi      = {10.1016/j.cplett.2004.06.011},
  fjournal = {Chemical Physics Letters},
}

@Article{Perdew2010,
  author   = {Perdew, John P. and Ruzsinszky, Adrienn},
  journal  = {Int. J. Quantum Chem.},
  title    = {Fourteen Easy Lessons in Density Functional Theory},
  year     = {2010},
  pages    = {2801--2807},
  volume   = {110},
  doi      = {10.1002/qua.22829},
  fjournal = {International Journal of Quantum Chemistry},
}

@Article{gould_step_2023,
  author    = {Gould, Tim},
  journal   = {J. Chem. Phys.},
  title     = {A step toward density benchmarking---The energy-relevant {\textquotedblleft}mean field error{\textquotedblright}},
  year      = {2023},
  issn      = {1089-7690},
  month     = nov,
  number    = {20},
  volume    = {159},
  doi       = {10.1063/5.0175925},
  fjournal  = {The Journal of Chemical Physics},
  publisher = {AIP Publishing},
}

@Misc{Aouina2026,
  author    = {Aouina, Ayoub and Tancogne-Dejean, Nicolas and Botti, Silvana},
  title     = {Functional and Density-Driven Errors in Density Functional Theory: Quantum Monte Carlo Benchmarks for Solids},
  year      = {2026},
  copyright = {Creative Commons Attribution 4.0 International},
  doi       = {10.48550/ARXIV.2605.14745},
  publisher = {arXiv},
}

@article{Kanungo2019,
  author  = {Kanungo, Bikash and
             Zimmerman, Paul M. and
             Gavini, Vikram},
  title   = {Exact exchange-correlation potentials
             from ground-state electron densities},
  journal = {Nature Communications},
  volume  = {10},
  pages   = {4497},
  year    = {2019},
  doi     = {10.1038/s41467-019-12467-0}
}

\end{document}